\documentclass[11pt,letterpaper]{article}

\usepackage[T1]{fontenc}
\usepackage{lmodern}
\usepackage[margin=1in,includefoot]{geometry}
\usepackage{microtype}
\usepackage{graphicx}
\usepackage{booktabs}
\usepackage[font=small]{caption}
\usepackage{verbatim}
\usepackage[nolist]{acronym}
\usepackage{xspace}
\usepackage[numbers,sort&compress]{natbib}
\usepackage{xurl}
\usepackage[hidelinks,pdfusetitle]{hyperref}
\newcommand{\ie}{\textit{i}.\textit{e}.,\xspace}
\newcommand{\eg}{\textit{e}.\textit{g}.,\xspace}
\newcommand{\fortnite}{\textit{Fortnite}\xspace}
\newcommand{\doi}[1]{\href{https://doi.org/#1}{\nolinkurl{doi:#1}}}

\title{Beyond the HUD: A Multimodal Pilot Study of Player Immersion in Video Games}
\author{%
  \href{https://orcid.org/0000-0001-7840-6228}{Marco Cremaschi}\textsuperscript{1}
  \qquad
  \href{https://orcid.org/0000-0002-4405-8234}{Aurora Saibene}\textsuperscript{2}\\[0.4em]
  \small \textsuperscript{1}DatAI Lab \qquad
  \textsuperscript{2}MultiMedia Signal Processing (MMSP) Laboratory\\
  \small Department of Informatics, Systems and Communication -- DISCo\\
  \small University of Milano-Bicocca, Viale Sarca 336, Building U14, 20126 Milan, Italy\\
  \small \href{mailto:marco.cremaschi@unimib.it}{marco.cremaschi@unimib.it}
  \qquad \href{mailto:aurora.saibene@unimib.it}{aurora.saibene@unimib.it}%
}
\date{}

\newcommand{\paperkeywords}{Player immersion,
video game interface design,
heads-up display (HUD),
player expertise,
physiological signals,
Immersive Experience Questionnaire (IEQ),
Fortnite}
\hypersetup{pdfauthor={Marco Cremaschi, Aurora Saibene},pdfkeywords={\paperkeywords}}

\begin{document}
\maketitle

\begin{abstract}
The video game industry prioritises the improvement of the user's gameplay experience, which is considerably increased by the perceived sense of being in the game, known as \textit{immersion}. The level of immersion depends on various factors, such as the game's content, the \acf{ui}, the \acf{hud}, and a player's expertise in a specific game. In fact, the more experienced is the player the less number of information is required on the screen to perceive immersion.
The player's level of immersion is usually measured by exploiting self-assessment questionnaires. However, it may benefit from the collection of objective measures derived from behavioural and physiological responses.
This paper presents the lessons learnt by devising an experimental protocol to assess player immersion while playing \fortnite with or without a standard \ac{hud}. The protocol includes the acquisition of both self-assessment and behavioural and physiological data. Solutions will be provided after having presented the observed results and issues deriving from the game tasks and used devices.
\end{abstract}


\section{Introduction}\label{sec:introduction}

Among the different interests raised in the human-computer interaction field mainly pertaining to the gaming industry, \textit{immersion} in video games has become an object of study to improve user experience.
The term \textit{immersion} refers to the degree of involvement and engagement that players experience during gameplay~\cite{Brown2004,Jennett2008}. Moreover, it is frequently associated with a sense of timelessness and a state of total absorption in the game world~\cite{Sanders2010}. Therefore, it represents a critical influencing factor for the gaming experience, involving perceptual and motor skills, learning outcomes, and emotional responses~\cite{Green2003}. 
In literature, the concept of \textit{immersion} is generally linked and defined by the concept of \textit{flow}, first introduced by the psychologist \textit{Mihály Csikszentmihalyi} in 1975~\cite{Csikszentmihalyi1975,Csikszentmihalyi2009}. The author defines flow as an \textit{optimal experience}, wherein individuals achieve a state of euphoria marked by complete focus on their activities, a loss of self-awareness, and an altered perception of time.

Considering the provided definitions, it can be stated that manipulating the user's immersion is crucial to enhance flow, which significantly influences the player's experience. The flow includes various factors, such as game avatar customisation, dynamic difficulty adjustment, structural characteristics, use of music, and storytelling. Each element collectively enhances player engagement and satisfaction~\cite{Sherry2004,Sanders2010,Bormann2015,Griffiths2017,Kristanto2018}.

Among these factors, the \acf{ui} is of particular importance. It serves not only as the primary interface for the player-game interaction but also acts as a layer that influences the entire gaming experience. However, the literature presents contrasting opinions on the effectiveness of informative elements in gaming interfaces. While some experts argue that these elements enhance user experience, others believe that they serve as distractions. Notably, the latter opinion aligns with the video game industry perspective, stating that such elements diminish the immersive experience by diverting the player's attention from the game narrative. In this context, it is possible to identify studies that try to understand the influence of non-diegetic and diegetic (\ie when no information is displayed) \ac{ui} on levels of immersion by using self-assessment questionnaires~\cite{Iacovides2015}.

According to the results presented by \textit{Iacovides et al.}~\cite{Iacovides2015} and exploiting self-assessment questionnaires, there is a significant difference in immersion levels considering various types of interfaces, particularly when expert players are involved. Notably, the diegetic \ac{ui} ensures a higher level of immersion. These findings seem to be justified by the fact that expert users possess both experience and a foundational understanding of game dynamics from past experiences~\cite{Iacovides2015}. In these conditions, the information in the \acf{hud} becomes less critical for aiding expert players during gameplay sessions. %
Under such circumstances, informative elements seem to distract the players and decrease their level of control of the game. However, the complete removal of \ac{hud} from the game is not feasible, as non-expert players (\ie newbies) lack experience with the game dynamics and require informational support.

Besides the use of questionnaires, that are inherently subjective, a way to measure immersion objectively is through the analysis of physiological responses, which can provide valuable information regarding the player's emotions during gameplay~\cite{Hughes2021}. For instance, \textit{Ravaja et al.}~\cite{Ravaja2006} have shown that violent video games can increase physiological arousal (\eg increase in heart rate, blood pressure, and perspiration), indicating a link between game content and physiological responses.
Despite the extensive research conducted using physiological signals, their use within the context of video games and game immersion remains limited.

For this reason, this study reports a pilot study intended to exploit both subjective and objective measures to better understand the physiological responses activated by game playing and suggest possible solutions to improve players' immersion.
This pilot study included only participants from our research groups and presented both experts, \ie \fortnite users who have engaged with the game for a minimum of two years, playing it at least one hour per week, and non-expert players, \ie users who know how to use a PlayStation console but have never played \fortnite. Expert players filled in a preliminary questionnaire titled ``Your Gaming Questionnaire'', to inform a new \ac{hud}. During the experiment, players' \ac{gsr}, \ac{eeg}, \ac{ppg}, and respiration data were recorded. The study involved three game sessions presenting or not the \ac{hud} and using a custom-designed island to minimise distractions and enhance player engagement via an in-game element that pushed them to battle against each other.

Players gave feedback after each game session. The players' feedback and physiological responses, as well as design heuristics, led to a new experimental design, which involved the redefinition of the \ac{hud} and the generation of a new island. The next experiments will include both expert and non-expert players, new physiological and ecological devices, and three gaming sessions presenting a standard \ac{hud}, no \ac{hud}, and a new \ac{ui}.

Therefore, we report some lessons learnt from (i) preparing \ac{ui}s that can optimise both expert and novice players' immersion in a \ac{tps} video game (\ie \fortnite), (ii) defining an experimental protocol for game immersion subjective and objective assessment, and (iii) performing a pilot study among our research groups, highlighting the encountered issues and suggesting some possible solutions.

\section{Context and Related Work}
\label{sec:related_works}

\textit{Immersion} is a widely used term by players, game designers, and developers to describe the experience of playing digital games~\cite{Rahman2017}. More precisely, immersion refers to the sensation of being deeply engaged and absorbed in the virtual environment, so much so that the player may lose track of time and feel a solid connection to the game world~\cite{Sanders2010}.
Therefore, it becomes a crucial factor in the gaming experience, impacting player engagement and the overall game success~\cite{Michailidis2018}.
This immersive experience is often associated with the concept of \textit{flow}, characterised by intense enjoyment and complete absorption in an activity, to the point where the individual loses self-awareness and becomes fully engrossed in the task at hand~\cite{Griffiths2017}. The state of flow is connected to the equilibrium between the player's proficiency and the difficulties posed by the game, leading to the activation of neural processes~\cite{Weber2009}. 

Improving immersion in video games can elevate the flow of experience. For example, customising game avatars has been proven to enhance player self-identification, gameplay satisfaction, and perceived game quality, fostering increased flow and immersion, ultimately leading to greater player loyalty~\cite{Kristanto2018}. Furthermore, the impact of background music in video games has been demonstrated to significantly influence the level of immersion~\cite{Sanders2010}.

Various techniques have been developed and utilised to assess immersion in video games. A common method involves the use of self-assessment questionnaires and surveys administered post-gameplay to assess players' immersion scores. These instruments often include items related to the player's sense of presence, flow, psychological absorption, and dissociation, addressing various aspects of the overall immersion experience~\cite{Brockmyer2009,Iacovides2015,Borderie2016}.

Another significant aspect related to immersion involves analysing this phenomenon starting from the video game \ac{ui}. The \ac{ui} (or \ac{hud}) plays a crucial role as it is the point of interaction between the player and the video game. It also acts as a filter for the player's game experience.
On this topic, a study compares the diegetic and non-diegetic \ac{ui} versions in the case of \emph{Battlefield 3}\footnote{Electronic Arts, \emph{Battlefield 3} (\url{https://www.ea.com/games/battlefield/battlefield-3}).}. The evaluation of both \ac{ui}s types is conducted through questionnaires to determine their impact on the overall gaming experience. Subsequently, the involvement experienced by novices and experts is analysed for each of the proposed \ac{ui} versions. In this case, an \textit{expert} refers to a player who spends at least half an hour per week on the specific game or game category. The findings indicate that players with expertise tend to experience higher immersion levels when the \ac{hud} is diegetic~\cite{Iacovides2015}.

\begin{table}[htbp]
    \caption{Four types of game interface elements illustrated with health indicators. Each type depends on whether the indicator belongs to the game's fiction and whether it appears in the 3D scene or as an overlay. Adapted from \href{https://www.gamedeveloper.com/design/user-interface-design-in-video-games}{Stonehouse (2014)} and \href{https://doi.org/10.1016/j.entcom.2018.01.003}{Peacocke et al. (2018)}.}
    \label{tab:hud-classification}
    \centering
    \small
    \setlength{\tabcolsep}{4pt}
    \begin{tabular*}{\linewidth}{@{\extracolsep{\fill}}lclp{0.43\linewidth}@{}}
        \toprule
        \textbf{Type} & \textbf{Part of the fiction?} & \textbf{Display location} & \textbf{Example of health feedback} \\
        \midrule
        Diegetic & Yes & 3D game space &
        \raggedright A health gauge built into the character's suit. \tabularnewline
        \addlinespace
        Non-diegetic & No & Screen overlay &
        \raggedright A health bar fixed to a corner of the screen. \tabularnewline
        \addlinespace
        Spatial & No & 3D game space &
        \raggedright A health bar floating above the character. \tabularnewline
        \addlinespace
        Meta & Yes & Screen overlay &
        \raggedright Blood at the edges of the screen after a hit. \tabularnewline
        \bottomrule
    \end{tabular*}
\end{table}

In addition to questionnaires and scales, physiological measures have been also explored~\cite{Nocco2026}. %
\textit{Granato et al.}~\cite{Granato2020} considered the respiration signal to infer players' emotion and adapt the video game status according to specific measures derived from the data. \textit{Hughes and Jordà}~\cite{Hughes2021} instead report more generally the biosignals commonly used in research on gaming, especially for rehabilitation purposes and/or targeting people with disabilities. The authors find that mostly \ac{emg}, \ac{eeg}, \ac{eda}, eye tracking with \ac{eog}, and \ac{ecg} non-invasive technologies are employed considering both user monitoring (passive mode) and affective gaming (active mode).
From the provided analyses, it emerges that \ac{emg} can be involved in an active modality and thus for game control or rehabilitation exercises. Instead, \ac{eeg} is efficient for emotion detection and neurological assessment in a passive mode, while its signals can be used actively for game control and to change the virtual environment. Eye tracking and \ac{eog} provide information on the user's fatigue and the points of interest in the visualised content, and more actively, these signals can be used to control games. \ac{ecg} allows stress monitoring and the level of engagement, as well as changes in environment and gameplay experience according to the monitored signals. These changes can be also detected from the \ac{eda} signals, which are good indicators of stress, panic, and other negative emotions.
The use of physiological signals could then be used to complement self-assessment questionnaires and determine \ac{ui}s and \ac{hud}s dynamic changes according to specific characteristics derived from these data. In general, some studies support this strategy to change video game settings automatically~\cite{kotsia2013affective}.
In fact, an adaptive user model is essential to complement the player's skills and enable the implementation of automatic game content alteration algorithms tailored to the individual user~\cite{Georgiou2017}, whose physiological data become an objective mean through which implement this adaptation. %

\ac{hud}s and tailored user experience acquire even more importance in the context of psychological engagement. In fact, they affect the efficacy of video games in providing opportunities for positive psychological engagement, such as flow-like phenomena %
elicited while playing the game and generally an increase of positively valenced emotions like happiness that could be associated with gaming achievements~\cite{Hull2013}.

In the next section, we present the setting proposed for a pilot study exploiting all the reported information, \ie self-assessment questionnaires, physiological devices, and different \ac{ui}s.

\section{Pilot Study}
In a previous work~\cite{Malaspina2023}, we proposed a concept design to assess game immersion by exploiting objective and subjective data collected from both expert and non-expert (novice) players enjoying a game of \fortnite presenting different \ac{ui}s. In what follows, information on the video game choice, and the experimental settings and protocol are reported.

\subsection{Game choice}
The selected \ac{tps} game is \fortnite, launched by Epic Games in 2017. It is a free-to-play multiplayer game that offers a \textit{Battle Royale} or a \textit{Creative} mode. In \textit{Battle Royale} mode, players/teams compete against each other to be the last person/team standing on a game field (\ie in our case, an island). Players can scavenge for weapons, resources, and other items to help them survive and eliminate other players from the game. The game unfolds in rounds, characterised by a diminishing playable area that forces players into closer proximity, escalating the probability of combat engagements. Instead, the \textit{Creative} mode allows players to build their own game, personalising the game field, the rules, and even the \ac{hud}~\cite{Cremaschi2024Fortnite,Cremaschi2025Fortnite}. The possibility of building up the game environment is one of the criteria for the game choice. Moreover, \fortnite is currently one of the most popular games in the world. In 2020, Epic Games announced that the number of registered players was 350 million and that players spent over 3.2 billion hours playing the game\footnote{Fortnite, 6 May 2020 (\url{https://x.com/FortniteGame/status/1258079550321446912}).}. On November 5th, 2023, it reached the record of 4.7 million players and 102 million hours of play\footnote{Fortnite, 5 November 2023 (\url{https://x.com/FortniteGame/status/1721210643888660633}).}.

\begin{figure}[htbp]
    \centering
    \includegraphics[trim={0 75bp 390bp 132bp},clip,width=\linewidth,
      alt={A gameplay screenshot is separated into three layers showing the landscape, the player character, and the on-screen indicators.}]{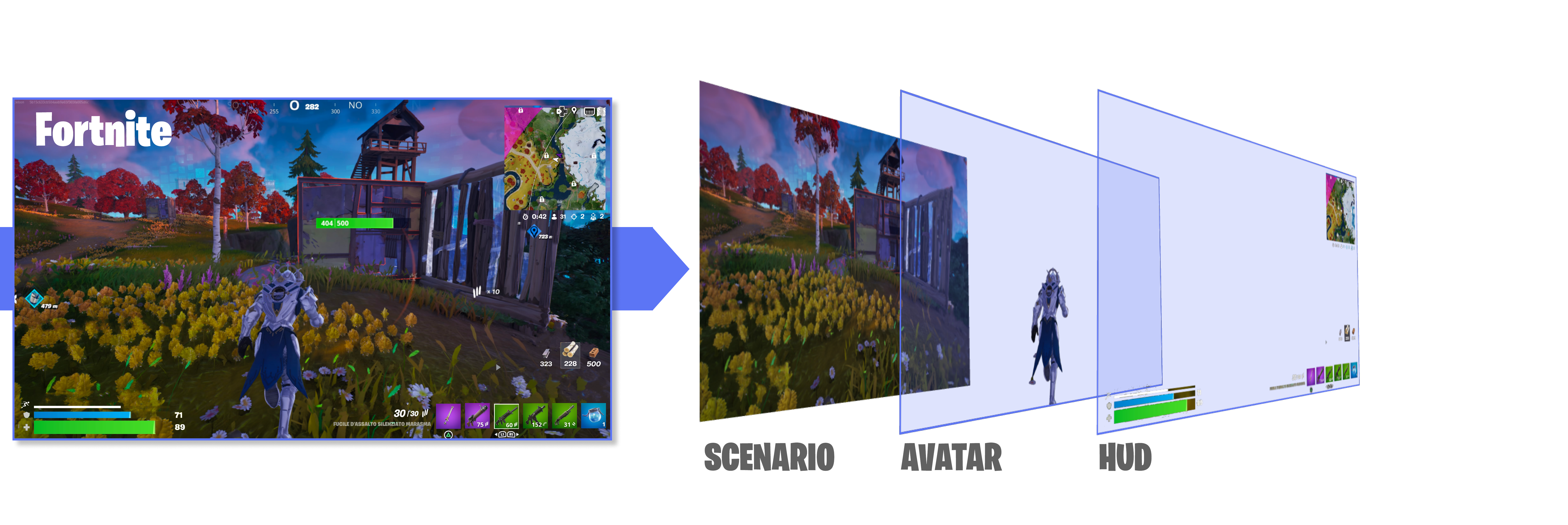}
    \caption{A \textit{Fortnite} gameplay frame (left) and its three visual layers (right). The heads-up display (HUD) overlays the minimap, status bars and inventory on the game environment and player avatar.}
    \label{fig:scenario-avatar-hud}
\end{figure}

\subsection{Experimental Settings}
\label{sec:expsettings}

The pilot study required the use and preparation of questionnaires, video recorders, physiological devices, and a gaming set. Considering the latter, a PlayStation 5 console was chosen and a DualSense wireless controller was employed.

For what concerns the questionnaires, three forms have been prepared to collect responses for the design of the \ac{hud}s and to be compiled during the experiment\footnote{The supplementary materials are available for consultation at: \url{https://unimib-datai.github.io/game-immersion/\#questionnaires}.}.
Firstly, a \textit{preliminary questionnaire} is intended to analyse the gaming preferences of users playing \ac{tps} games at least half an hour per week. 
The questionnaire prompts users to provide their opinion on the \ac{hud} elements of \fortnite that may require modification, relocation, or exclusion to enhance the gaming experience. These responses are then used to define the \ac{hud}s to be used during the experiment.

Secondly, the remaining two questionnaires are employed during the experiment. While preparing the participant to perform the required tasks, a \emph{pre-test questionnaire} is used to collect demographics on the subjects and their gaming expertise, establishing if the participant is an expert or a novice player. After each game session, the \ac{ieq} devised by \textit{Jennett et al.}~\cite{Jennett2008} is instead used to survey the general experience of immersiveness~\cite{Iacovides2015}. Notice that \ac{ieq} has five dimensions related to different aspects of an immersive experience, \ie (i) cognitive involvement, (ii) emotional involvement, (iii) real-world dissociation, (iv) challenge, and (v) control. This questionnaire is composed of 31 questions to be answered with a 5-point scale, providing a precise self-assessment of immersion.

In addition to questionnaires, monitoring devices comprising webcams and wearable physiological devices are set to provide possibly objective measures to evaluate immersion. Starting from the first type of devices, the EMEET SmartCam C980 Pro\footnote{EMEET C980 Pro specifications (\url{https://emeet.com/products/webcam-c980-pro}).} is placed in front of the participant and used to capture video recordings (1080P HD video resolution) to be employed for face tracking and behaviour analysis. A study~\cite{Baltrusaitis2018} reported the effective use of video recordings to detect a participant's facial behaviour. Moreover, a second webcam was placed in a higher position where the participant could not see it and used to monitor the participant to detect excessive movements that could influence the quality of physiological signals and ensure that the setting was maintained during the whole game session.

Considering the physiological devices, different users' responses can be detected by different physiological signals (Section \ref{sec:related_works}). In this pilot study, we focused on the recording of (i) \ac{eeg} signals, providing information-rich data on the participant's cognitive load and emotions, (ii) \ac{gsr}, used to detect the increase in the participant arousal (engagement in the game in terms of emotion), (iii) \ac{ppg} signals, to rapidly assess stress, and (iv) respiration data to detect aroused emotions. The \emph{Unicorn Brain Interface}\footnote{g.tec, Unicorn eight-channel EEG system (\url{https://www.gtec.at/product/unicorn-hybrid-black-bci-platform/}).} (Unicorn) is used to record the \ac{eeg} signals with the default eight-electrode set (Fz, C\{3, z, 4\}, Pz, PO\{7, 8\}, and Oz plus ground and reference sensors placed on the subjects' mastoids).\\ \ac{gsr} and \ac{ppg} signals are acquired with the \textit{Shimmer 3 GSR+ unit}\footnote{Shimmer, GSR+ User Guide (\url{https://www.shimmersensing.com/support/documentation/shimmer3/hardware/gsr-plus/}) and Optical Pulse Sensor User Guide (\url{https://www.shimmersensing.com/support/documentation/shimmer3/hardware/optical-pulse/}).} (Shimmer GSR). 
The \emph{Shimmer 3 EMG Unit}\footnote{Shimmer, EMG User Guide (\url{https://www.shimmersensing.com/support/documentation/shimmer3/hardware/emg/}) and ECG User Guide, Section~4.6 (\url{https://www.shimmersensing.com/support/documentation/shimmer3/hardware/ecg/}).} (Shimmer EMG) is instead used to record the respiration demodulation through \ac{ecg} data~\cite{Malaspina2023,Redmond2013}.

\begin{table}[htbp]
    \caption{Devices, sampling rates and sensor placement for electroencephalography (EEG), galvanic skin response (GSR), photoplethysmography (PPG) and respiration, as specified in the protocol by Malaspina et al.~\cite{Malaspina2023}.}
    \label{tab:sensor-specifications}
    \centering
    \small
    \setlength{\tabcolsep}{4pt}
    \begin{tabular*}{\linewidth}{@{\extracolsep{\fill}}llrp{0.45\linewidth}@{}}
        \toprule
        \textbf{Signal} & \textbf{Device} & \textbf{Sampling rate} & \textbf{Configuration and placement} \\
        \midrule
        EEG & Unicorn Brain Interface & 250~Hz &
        \raggedright Eight 24-bit channels at Fz, C3, Cz, C4, Pz, PO7, PO8 and Oz, with ground and reference electrodes on the mastoids. \tabularnewline
        \addlinespace
        GSR & Shimmer 3 GSR+ & 128~Hz &
        \raggedright Two electrodes on the index and little fingers of the left hand. \tabularnewline
        \addlinespace
        PPG & Shimmer 3 GSR+ & 128~Hz &
        \raggedright Optical pulse sensor on the earlobe. \tabularnewline
        \addlinespace
        Respiration & Shimmer 3 EMG & 128~Hz &
        \raggedright Two electrode pairs along the midclavicular lines and a reference electrode to the right of the sternum. \tabularnewline
        \bottomrule
    \end{tabular*}
\end{table}

\begin{figure}[htbp]
    \centering
    \includegraphics[width=0.54\linewidth,
      alt={The EEG cap, finger electrodes and optical pulse sensor, and leads for monitoring respiration are laid out on a table.}]{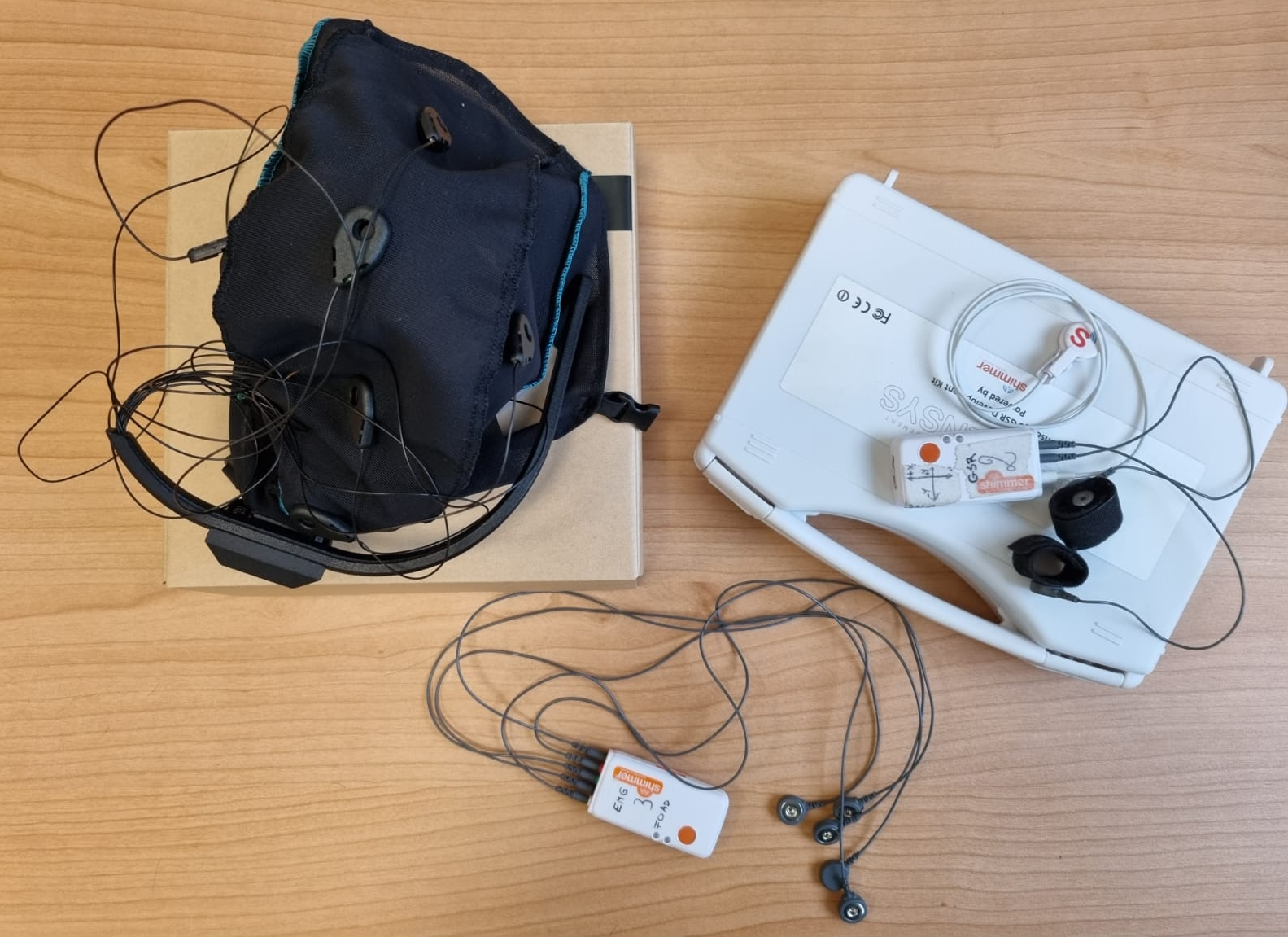}
    \caption{Wearable sensors used in the pilot study. The Unicorn cap (upper left) recorded EEG, the Shimmer 3 GSR+ unit (upper right) recorded skin conductance and pulse, and the Shimmer 3 EMG unit (bottom) monitored respiration.}
    \label{fig:sensors}
\end{figure}

\subsection{Experimental Protocol}
\label{sec:experimental-protocol-1}

This pilot study included only participants from our research groups and presented both \fortnite expert and non-expert players. 
Non-expert players were involved to better understand how expertise affects the definition of the \ac{hud} and how it adjusts to diverse users. The players are informed of the different phases of the experiment which consist of (i) pre-test questionnaire completion (Section~\ref{sec:expsettings}), (ii) physiological device setting, and (iii) game playing\footnote{A video demonstration of the experimental procedure is available on the study website at \url{https://unimib-datai.github.io/game-immersion/} and on Dailymotion at \url{https://www.dailymotion.com/video/k2EezbAhKZSTnOAOowW}.}. The latter phase is conducted by asking the participant to sit in the prepared gaming station. The station has been designed to isolate the players from their surroundings, enhancing their focus on game completion.

\begin{figure}[htbp]
    \centering
    \includegraphics[width=0.68\linewidth,
      alt={A partition separates the participant's gaming station on the left from the researcher's monitoring station on the right. Two webcams face the participant.}]{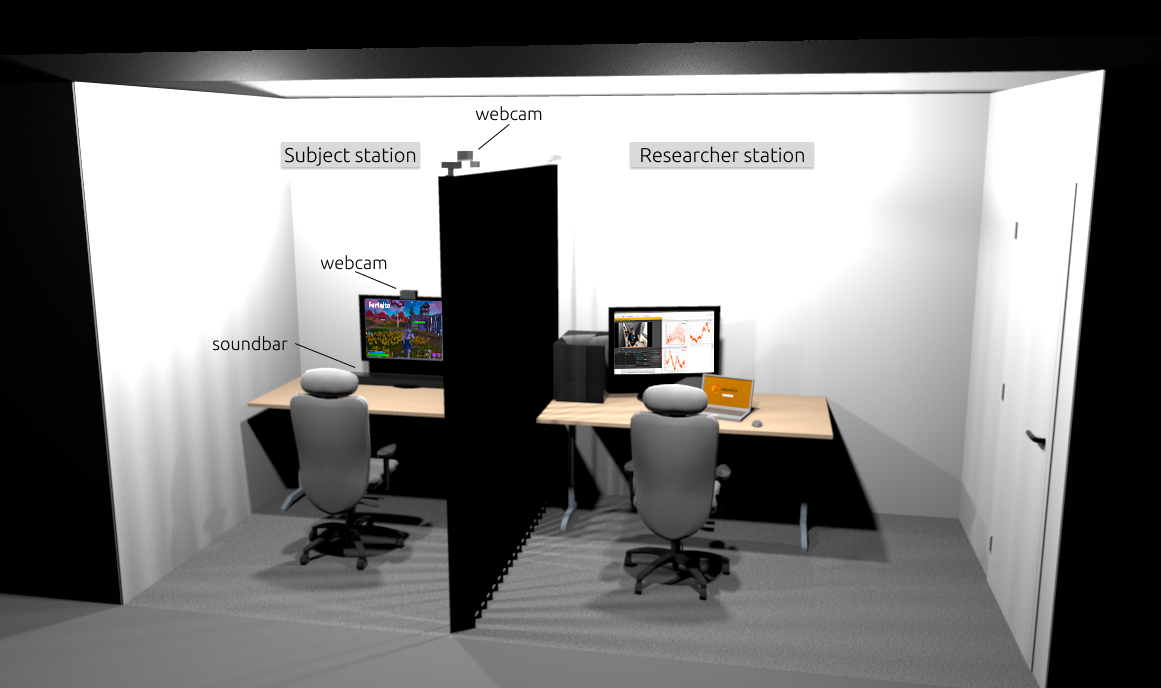}
    \caption{3D reconstruction of the laboratory setup. A partition separates the gaming station (left) from the monitoring station (right). The camera above the screen recorded facial expressions, while the camera on the partition captured movements that could affect the physiological signals.}
    \label{fig:room-setting}
\end{figure}
The game-playing phase is divided into three sessions, \ie (i) standard \textit{Battle Royale}, (ii) island v.1 with \ac{hud}, and (iii) island v.1 without \ac{hud}. After phases (ii) and (iii), the player was asked to complete the \ac{ieq}.

Notice that an expert player is chosen from the involved research groups to act as a team member in session one and as an opponent in the other sessions. From now on this player is called \ac{rep}. The \ac{rep} knows all the game phases and acts according to an established game schedule\footnote{Script file: Opponent Script (\url{https://unimib-datai.github.io/game-immersion/\#documents}).}. Moreover, the \ac{rep} plays in a separate room to avoid any interference with the participant's ongoing game.

The first game is a standard \textit{Battle Royale} during which the participant faces the challenge of survival against 98 unknown players, forming a cooperative duo with the \ac{rep}. Non-expert players receive information about the gameplay (\eg game dynamics and controls) through an in-game tutorial.

At the end of phase (i), both expert and non-expert players are provided with a brief explanation of the tasks for the next two matches\footnote{Brief file: Experiment details (\url{https://unimib-datai.github.io/game-immersion/\#documents}).}. The player is presented with a map of the island v.1 (Figure~\ref{fig:island}) featuring a top view and various camera angles. The island\footnote{The map id is 8672-9070-7030. Additional details on \url{https://fortnite.gg/island?code=8672-9070-7030}.} was developed using the \textit{Unreal Editor for Fortnite} (UEFN) software\footnote{Unreal Editor for Fortnite, Epic Developer Community: \url{https://dev.epicgames.com/documentation/en-us/fortnite/unreal-editor-for-fortnite}.} by \textit{Epic Games}, which allows to design, develop and publish levels inside the \fortnite universe (\textit{Creative} mode). 
The island has been designed to have adequate dimensions for a 1v1 clash, which is the game condition adopted for the game-playing phases (ii) and (iii). The elements of the game, as well as the avatar, have been designed/selected not to be excessively distracting, thus avoiding any negative impact (\ie distraction) on the player. The goal is to land on the marked X (blue pin), then proceed towards the city located in the north-east (green pin). Landscape elements (depicted by the yellow line) have been added to the map to guide the player along a specific route (illustrated by the dotted red line). The player's trajectory is also influenced by the storm (purple circle). In \fortnite, the storm is a dynamic gameplay element that serves as a primary mechanic in the Battle Royale mode. It is essentially a deadly force field that continuously shrinks the playable area, pushing players closer together and forcing engagements. In the experimental scenario, the storm would close in on the city,  and upon reaching this location, the player could initiate the battle with their opponent.

\section{Results and Discussion}
\label{sec:experiments-results}

The pilot study involved 51 expert players in the preliminary questionnaire completion, while the in-laboratory experiment was performed by 4 experts and 5 non-expert players.

This section discusses separately the observations made by analysing the preliminary questionnaire, the game contents and dynamics, and the issues deriving from the use of the physiological devices.

\subsection{Preliminary questionnaire outcome} 

\begin{figure}[t]
  \captionsetup{margin=6pt}
  \begin{minipage}[t]{0.5\textwidth}
    \centering
    \includegraphics[width=0.8\textwidth,
      alt={The standard \fortnite HUD.}]{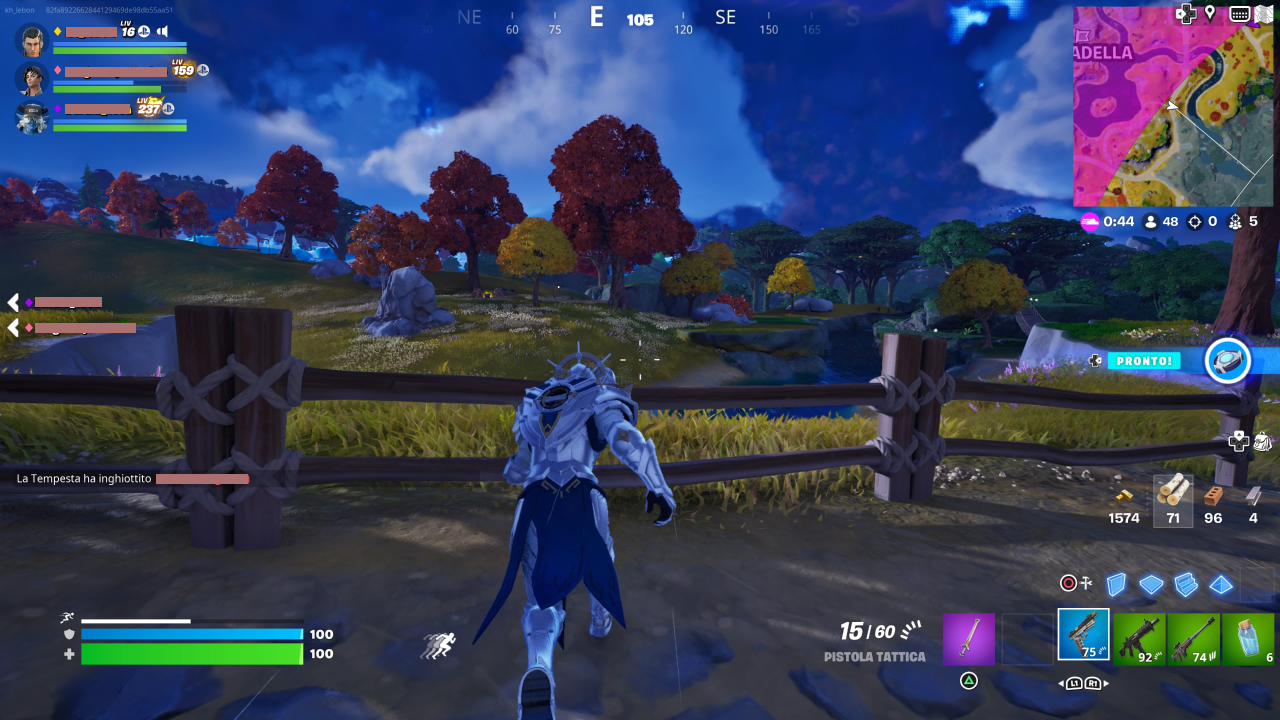}
    \caption{Standard \textit{Fortnite} HUD assessed by 51 players in the preliminary survey. Material counts and a horizontal row of building controls appear above the inventory.}
    \label{fig:HUD-standard}
  \end{minipage}\hfill
  \begin{minipage}[t]{0.5\textwidth}
    \centering
    \includegraphics[width=0.8\textwidth,
      alt={The modified HUD.}]{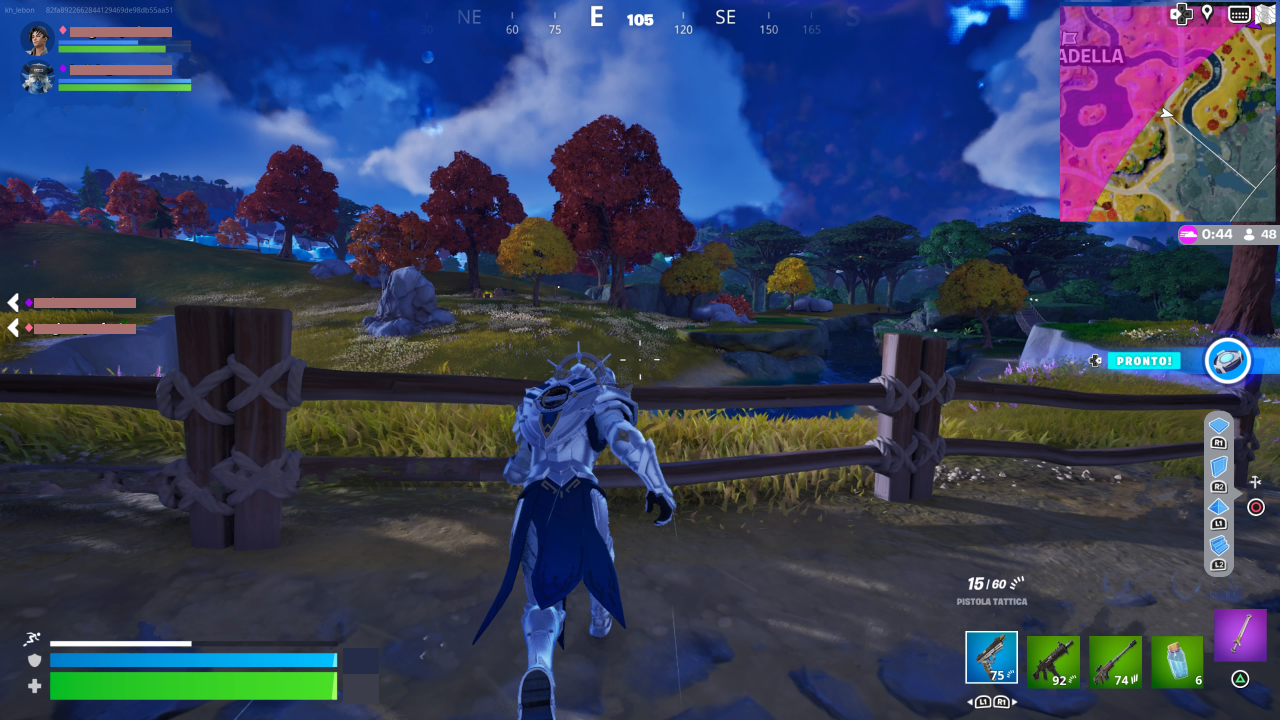}
    \caption{Proposed HUD based on player feedback. The redesign enlarges the health and shield bars, removes material counts and stacks the building controls along the right edge.}
    \label{fig:HUD-modified}
  \end{minipage}
\end{figure}

The preliminary questionnaire on the existing \fortnite \ac{hud} (Figure~\ref{fig:HUD-standard}) only is analysed. Considering the surveyed answers on the current \ac{hud} and applying design principles (\eg heuristics)~\cite{Federoff2002} for creating immersive \ac{hud}, the following potential modifications were identified. Firstly, the removal of any perceived unnecessary information, such as player information, elimination count, game platform icon, microphone indicator, and team indicator. The increase in size of some items, such as the game mini-map, health bar, and stamina bar. A change to the colour palette (\eg the player's cursor on the minimap), and the addition of backdrop components to improve readability (\eg storm timing, amount of foes, and running icon). Finally, the relocation of some elements was asked, such as verticalisation of material indicators and reduction of \ac{hud} elements margins.

\begin{figure}[t]
  \captionsetup{margin=6pt}
  \begin{minipage}[t]{0.5\textwidth}
    \centering
    \includegraphics[width=0.8\textwidth,
      alt={The Island v.1.}]{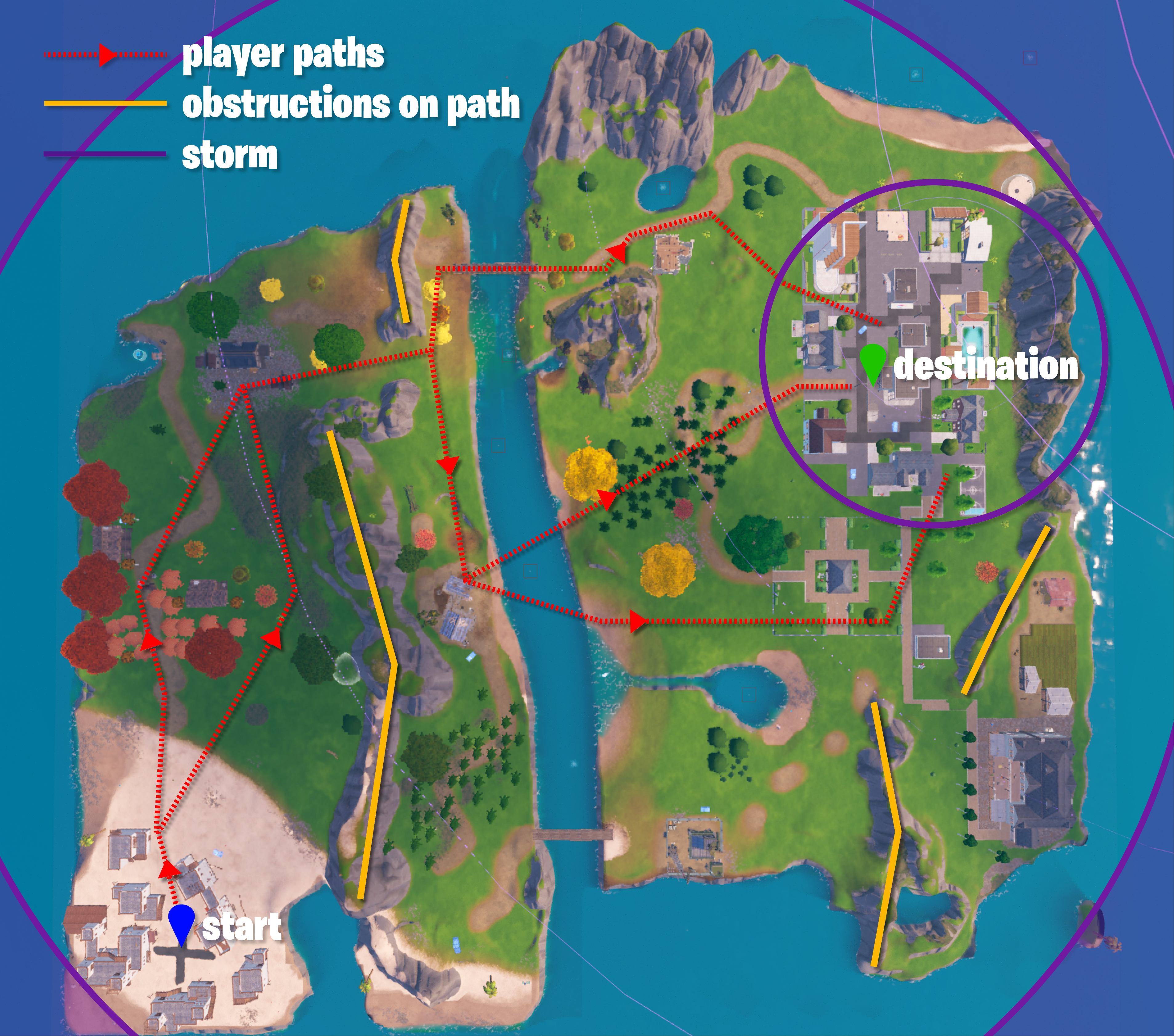}
    \caption{Island v.1, used with and without the HUD in the pilot study. Red dotted lines mark possible routes from the landing site (blue pin) to the town (green pin) as the storm closes in.}
    \label{fig:island}
  \end{minipage}\hfill
  \begin{minipage}[t]{0.5\textwidth}
    \centering
    \includegraphics[width=0.8\textwidth,
      alt={The Island v.2.}]{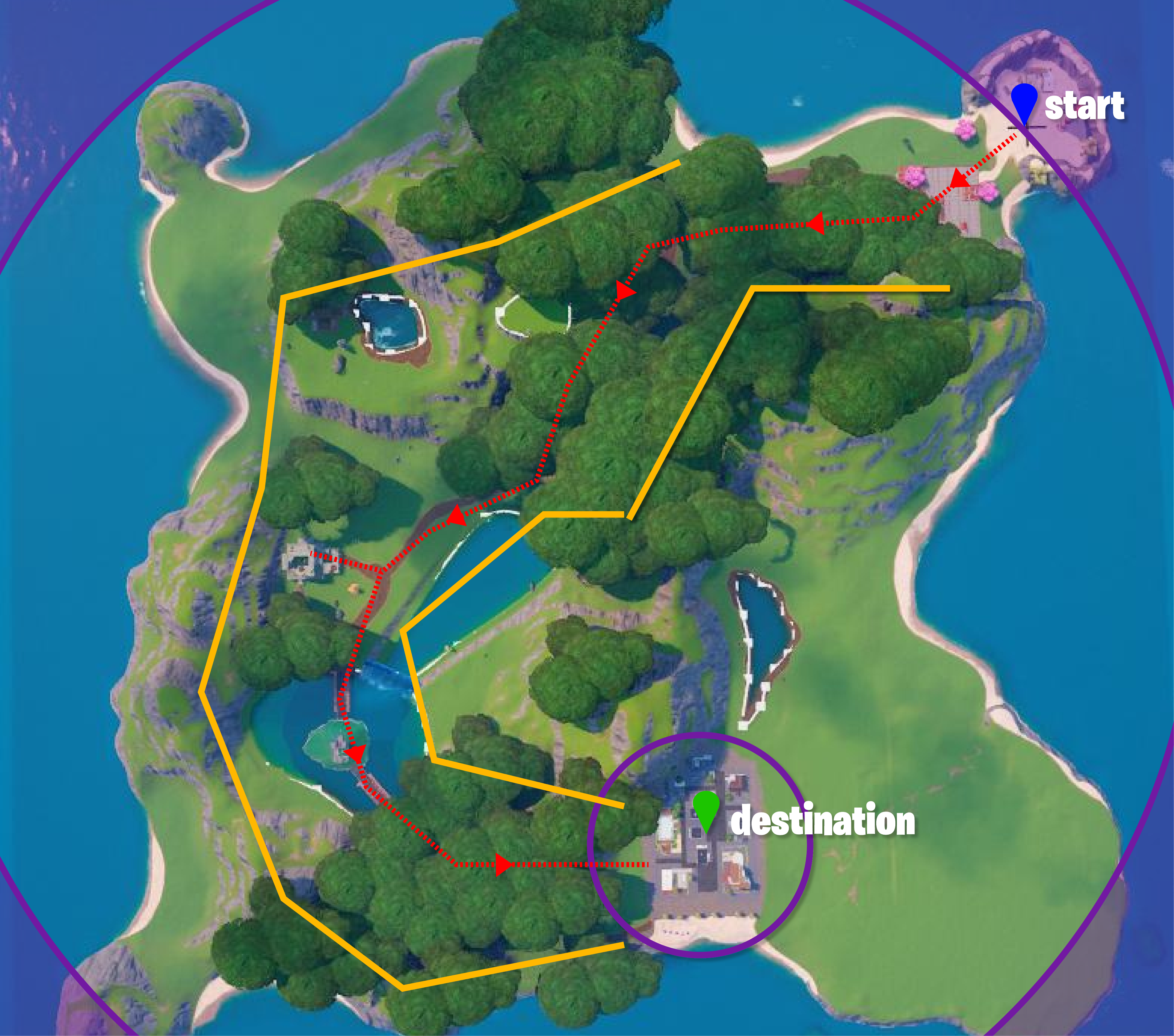}
    \caption{Island v.2, designed for the follow-up study. The wooded route allows time to record a physiological baseline before players encounter non-player characters and then face their opponent.}
    \label{fig:island2}
  \end{minipage}
\end{figure}

\subsection{Map, HUDs, and gameplay}

The physiological signals were visually inspected by experts and revealed that the game environment and task design did not allow a clear assessment of emotional variations due to changes in the game phases, such as initial exploration, opponent spotting, and battle engagement while navigating the map  (Figure ~\ref{fig:island}). For this reason, a new island was developed (Figure ~\ref{fig:island2}) with the intent of using it in a future experiment. The new map should enable a clearer separation into regions, each with its own characteristics. For example, a medium-length path rich in vegetation was designed with the aim of providing an environment in which the subject can relax and thus identify a baseline for the physiological signals while already being in the game. \ac{npcs} were not initially included in the first map, which resulted as an inhabited area. In the second one, instead of just randomly walking around the environment, \ac{npcs} have been placed in the central section, with the aim of allowing the player to engage in less alienating environments and provide an initial encounter with characters placed in a well-defined location. The definition of the new map has also benefited from the analysis of the IEQ responses for both game sessions. The second version of the island  is depicted in (Figure ~\ref{fig:island2}). 
Moreover, the questionnaire results led to the definition of a new \ac{hud} (Figure~\ref{fig:HUD-modified}).
The \ac{hud} has been developed using UEFN and the Verse language\footnote{Epic Games, Verse Language Reference (\url{https://dev.epicgames.com/documentation/en-us/fortnite/verse-language-reference}).}. Among the main changes to the \ac{hud} we highlight: a movement of the interface elements towards the edge of the screen, the removal of the bars relating to the player's life at the top left, the elements indicating the materials in order to reduce the space occupied on the screen. With the same objectives, weapons-related elements have also been modified.

\subsection{Wearable physiological devices}
While the employed physiological devices (Section~\ref{sec:expsettings}) have been used in different studies, their compatibility with a game setting is limited.
In fact, the participants declared that they were not comfortable with the Unicorn and Shimmer devices, which sometimes impeded them to have a better immersion in the game.
A possible solution to this problem could be represented by the use of more ecological devices such as the Muse headband\footnote{Muse 2 product specifications (\url{https://eu.choosemuse.com/products/muse-2-premium-subscription-bundle}).}. This device is ready-to-use and can be easily worn by the participants themselves. Moreover, it presents multiple sensing technologies that allows the acquisition of \ac{eeg} and \ac{ppg} data avoiding possible synchronisation problems between the devices. Moreover, the participant will be asked to use a smart band to further improve the ecological validity of the study, considering the typical presence of \ac{ppg} and \ac{eda} technologies. Surely, the trade-off between comfort, portability, data quantity, and quality will be explored to further understand the efficacy of these devices in recognising immersion levels.

\section{Conclusion and Future Work}
\label{sec:conclusion-future-works}

\begin{figure}[ht]
    \centering
    \includegraphics[width=0.55\textwidth,
      alt={Representation of the process used in the experimentation.}]{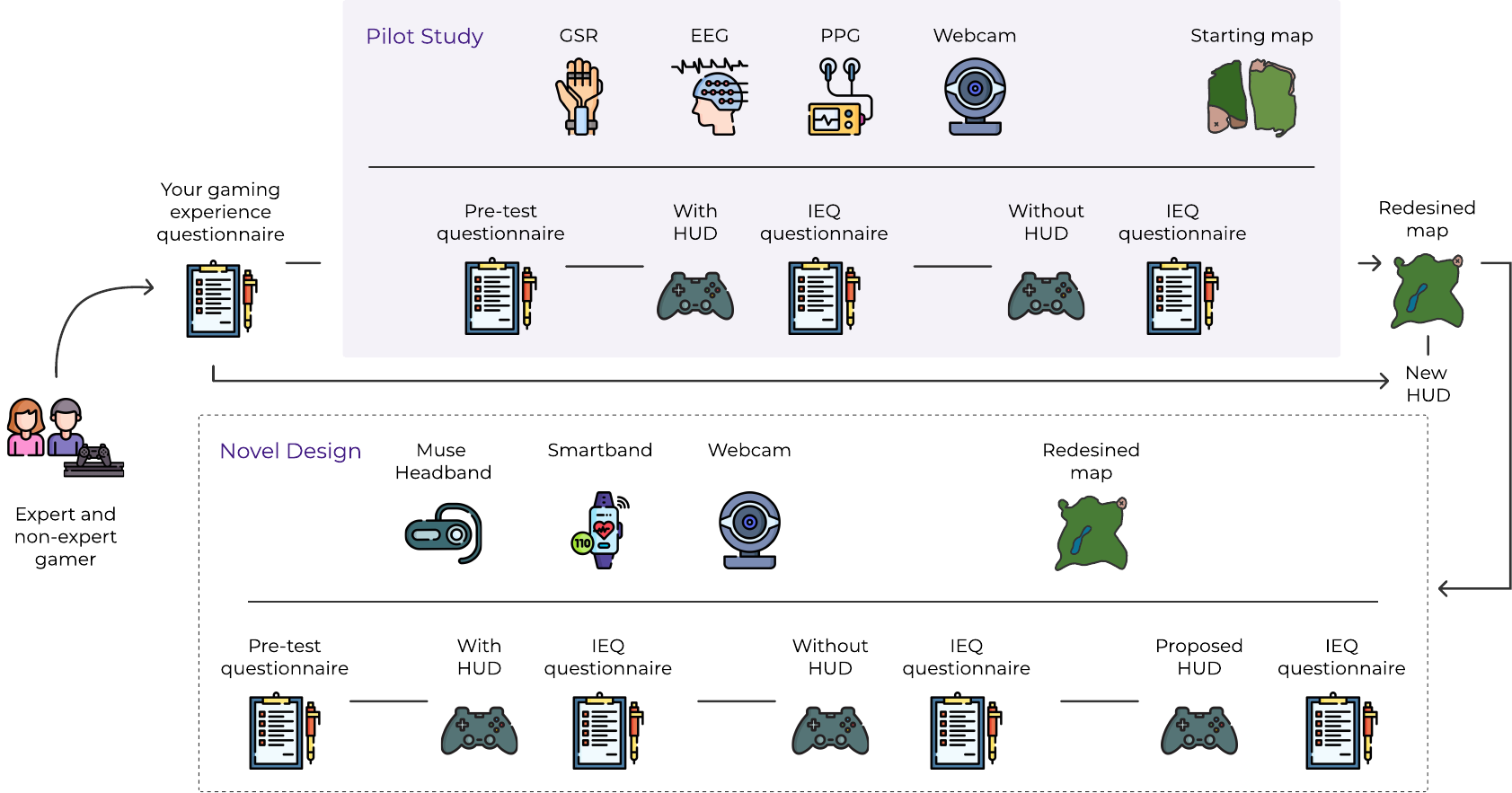}
    \caption{The pilot study (top) compared play with and without the standard HUD on island v.1. The proposed follow-up (bottom) adds the redesigned HUD on island v.2 and limits the no-HUD condition to experts. In both protocols, players complete the Immersive Experience Questionnaire (IEQ) after each test match.}
    \label{fig:process}
\end{figure}

The observations made in Section~\ref{sec:experiments-results} will be used to devise a novel experimental design. In a future study, both expert and non-expert players will be involved and allowed to wear the physiological devices autonomously as they would at their own gaming station to improve the ecological validity of the study. The pre-test questionnaire and the \ac{ieq} will be maintained, considering that important information has been derived from the users' responses. The game sessions will be four and change according to the exploitation of the new map and \ac{hud}: (i) adaptation to the game; controlled game experience in the island v.2 (ii) with the standard \ac{hud} for both expert and non-expert players, and (iii) without the \ac{hud} for expert players only; and (iv) island v.2 game experience for both expert and non-expert players with the ``proposed \ac{hud}'' created using players' opinions and literature heuristics.
Figure ~\ref{fig:process} summarises the reported future work and depicts the differences between the pilot study and the novel experimental design.

\begin{acronym}
\acro{ai}[AI]{Artificial Intelligence}
\acro{dda}[DDA]{Dynamic Difficulty Adjustment}
\acro{ecg}[ECG]{electrocardiogram}
\acro{eda}[EDA]{electrodermal activity}
\acro{eeg}[EEG]{electroencephalographic}
\acro{eog}[EOG]{electrooculogram}
\acro{emg}[EMG]{electromyogram}
\acro{gsr}[GSR]{Galvanic Skin Response}
\acro{hud}[HUD]{Heads-Up Display}
\acro{ieq}[IEQ]{Immersive Experience Questionnaire}
\acro{npcs}[NPCs]{Non-player Characters}
\acro{ppg}[PPG]{photoplethysmographic}
\acro{rep}[REP]{Research Expert Player}
\acro{tps}[TPS]{third person shooter}
\acro{ui}[UI]{User Interface}
\acro{vr}[VR]{Virtual Reality}
\end{acronym}

\bibliographystyle{plainnat}
\bibliography{sample-base}

\end{document}